\documentclass[amsmath,amssymb,aps,prx,reprint,superscriptaddress]{revtex4-2}

\usepackage{amsmath,amsfonts,amssymb}
\usepackage[table]{xcolor}
\usepackage{graphicx}
\usepackage{multirow}
\usepackage[version=4]{mhchem}
\usepackage{makecell}
\usepackage{pgf}
\usepackage{booktabs}
\usepackage[english]{babel}
\usepackage{bm}
\usepackage{verbatim}
\IfFileExists{academicons.sty}{\ifdefined\XeTeXversion\usepackage{academicons}\fi}{}
\usepackage{hyperref}
\hypersetup{colorlinks=true,linkcolor=blue!40!black,citecolor=blue!40!black,urlcolor=blue!40!black}
\newcommand{\CellMin}{0}
\newcommand{\CellMax}{0.4}
\colorlet{cmin}{green!10!white}
\colorlet{cmed}{yellow!20!white}
\colorlet{cmax}{red!20!white}
\newcommand{\ColorCell}[1]{%
  \begingroup
  \pgfmathsetmacro{\val}{#1}%
  \pgfmathsetmacro{\norm}{(\val-\CellMin)/(\CellMax-\CellMin)}%
  \pgfmathsetmacro{\norm}{max(min(\norm,1),0)}%
  \pgfmathtruncatemacro{\pctint}{round(\norm*100)}%
  \ifnum\pctint<50
    \pgfmathtruncatemacro{\mix}{round(100-2*\pctint)}%
    \edef\temp{\noexpand\cellcolor{cmin!\mix!cmed}}%
  \else
    \pgfmathtruncatemacro{\mix}{round(200-2*\pctint)}%
    \edef\temp{\noexpand\cellcolor{cmed!\mix!cmax}}%
  \fi
  \temp #1%
  \endgroup
}
\DeclareMathOperator{\sech}{sech}

\newcommand{\DWfigure}[2]{%
  \IfFileExists{figures/#2}{\includegraphics[width=#1]{figures/#2}}{%
    \fbox{\parbox[c][24mm][c]{0.89\linewidth}{\centering
      \texttt{figures/#2}}}}}
\begin{document}
\raggedbottom

\title{Relativistic dynamics of the sliding ferroelectric domain wall}

\author{Yubai Shi}
\affiliation{Zhejiang Key Laboratory of Magnetic Materials and Applications, Ningbo Institute of Materials Technology and Engineering, Chinese Academy of Sciences, Ningbo 315201, China}
\affiliation{Advanced Interdisciplinary Sciences Research Center, Ningbo Institute of Materials Technology and Engineering, Chinese Academy of Sciences, Ningbo 315201, China}
\affiliation{College of Materials Science and Opto-Electronic Technology, University of Chinese Academy of Sciences, Beijing 100049, China}

\author{Changming Ke}
\email{kechangming@westlake.edu.cn}
\affiliation{Department of Physics, School of Science and Research Center for Industries of the Future, Westlake University, Hangzhou, 310030, China}
\affiliation{Institute of Natural Sciences, Westlake Institute for Advanced Study, Hangzhou, Zhejiang 310024, China}

\author{Ri He}
\email{heri@nimte.ac.cn}
\affiliation{Zhejiang Key Laboratory of Magnetic Materials and Applications, Ningbo Institute of Materials Technology and Engineering, Chinese Academy of Sciences, Ningbo 315201, China}
\affiliation{Advanced Interdisciplinary Sciences Research Center, Ningbo Institute of Materials Technology and Engineering, Chinese Academy of Sciences, Ningbo 315201, China}
\affiliation{College of Materials Science and Opto-Electronic Technology, University of Chinese Academy of Sciences, Beijing 100049, China}

\date{\today}

\begin{abstract}
The speed of light sets the ultimate speed limit for particles, whereas the speed of sound in solids is expected to impose an analogous limit on the ferroelectric domain wall (DW) motion. However, conventional ferroelectric DW is difficult to reach the limit regime due to the damping caused by large Peierls barriers. Sliding ferroelectrics are characterized by ultralow damping dynamics of DW. Here, we demonstrate that DW velocity can reach the limit in sliding ferroelectrics. Using large scale atomistic simulations with first-principles accuracy, we investigate DW dynamics in sliding ferroelectrics h-BN, g-GaN, 3R-MoS$_2$, 3R-WSe$_2$, and $\gamma$-InSe. As driven by the external field, their limiting velocities match the speed of sound in the corresponding acoustic phonon modes, and the DWs exhibit obvious relativistic motion with Lorentz-like contraction. Furthermore, the electric field and temperature dependent DW motions of h-BN and g-GaN are governed by the relativistic-corrected superlubric motion model, with the cooling-promoted motion, while the others show temperature-insensitive behavior. The results establish a connection between phonon propagation and the limiting velocities of sliding ferroelectric DWs, providing key insights into the fundamental limits of ferroelectric DW dynamics.
\end{abstract}

\maketitle

\section{Introduction}
\label{sec:intro}

The speed of light in vacuum sets the upper limit for particle motion in special relativity \cite{einstein1905adp}. An analogous limit can emerge for solitons in condensed matter, where the characteristic speed is set by a collective excitation of the host material \cite{currie1977pra,how1989prb,haldane1983prl, kim2014prb,oh2017prb,rice1976prl}. In a low-dissipation ferromagnet, driven domain walls (DWs) approach the maximum magnon group velocity and exhibit velocity saturation consistent with Lorentz contraction \cite{caretta2020science}. For ferroelectric DWs, the group velocity of the acoustic branch at $\Gamma$ point is the corresponding limit \cite{shi2025prb,ghosal2025arxiv}. Ferroelectric DWs should exhibit relativistic dynamics when accelerated to close the limiting velocity.

However, accessing this velocity regime remains challenging
in conventional ferroelectrics owing to damping
and  domain nucleation. Under weak fields, atomically narrow DWs can experience substantial Peierls barriers, and the thermal vibration generated by crossing the barrier leads to expensive energy dissipation \cite{yang2019prb,miller1960pr,burtsev1983ferro,yang2020prl,wang2014jap,meyer2002prb}. Consequently, their terminal velocities balanced with damping typically remain orders of magnitude below the acoustic saturation (e.g. for PbTiO$_3$ 180$^\circ$ DWs, \textasciitilde{}100 m/s versus \textasciitilde{}3000 m/s) \cite{liu2016nature,jo2009prl,mcgilly2015naturenano,mcgilly2016nanoletter}. Although it can theoretically accelerate to the limit under strong fields, nucleation of new domains, followed by subsequent growth and coalescence interrupt the propagation of an isolated DW \cite{lee2021apr}. And the devices breakdown under the strong field in the experiment can also be an obstruction \cite{molotskii2003prl}. These constraints make it difficult to track how a single DW accelerates and deforms as it approaches its limiting velocity. Therefore, the DW dynamics approaching the limiting velocity remains an open issue.

Sliding ferroelectrics offer access to this regime \cite{li2017acsnano,wu2021acsnano,wu2021pnas,stern2021science,bian2024science,gao2024prl,yang2024prl,wang2024prl,qin2024science,wang2024nature}. Their exceptionally wide DWs (\textasciitilde 10 nm) results in very small Peierls barriers and can propagate fast with near zero damping \cite{shi2025prb,ke2025prl,he2024acta,yasuda2024science}. The symmetry of the stackings prohibits nucleation which also favors sustained propagation of DWs. Within a uniformly stacked domain, $C_3$ symmetry forbids a net in-plane force driving relative layer sliding under an out-of-plane electric field \cite{bennett2024prb,deng2025prb,wang2026prl,xu2026cpl,raab2026naturemater}. The symmetry is broken at pre-existing DWs, where the field can drive local sliding. This selective coupling of electric field and interlayer sliding only allows the electric field to accelerate pre-existing DWs while suppressing the nucleation of new domains in uniformly stacked regions \cite{wang2025prb,ke2025prl,chen2026prx}. The above characteristics of sliding ferroelectrics make it possible to study the DW dynamics approaching limiting velocity.

\begin{figure}[!htbp]
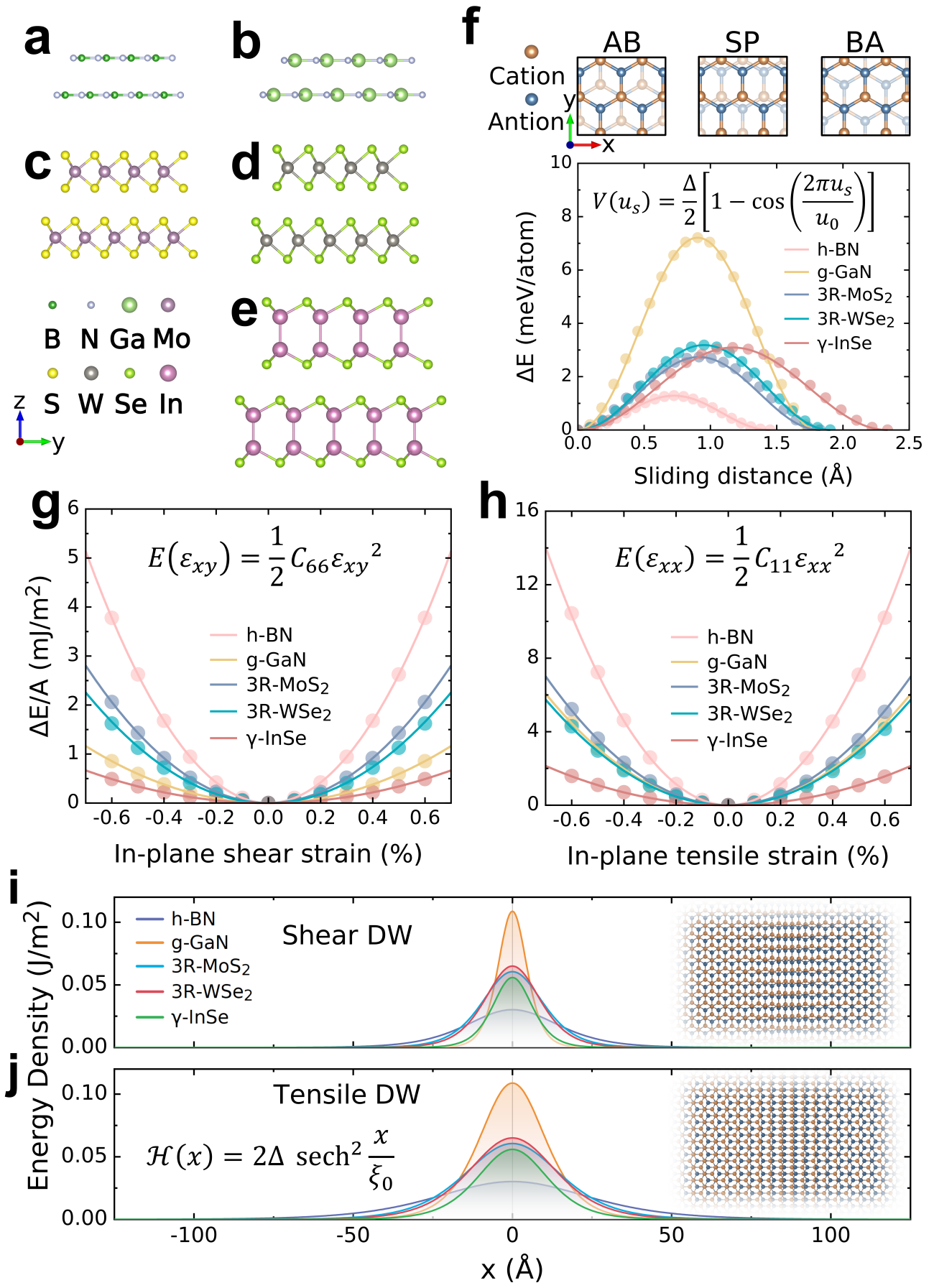

  \centering
  \DWfigure{\linewidth}{fig1.png}
  \caption{\textbf{Basic properties of sliding ferroelectrics.} \textbf{a-e} The atomic structure of bilayer sliding ferroelectrics h-BN, g-GaN, 3R-MoS$_2$, 3R-WSe$_2$, and $\gamma$-InSe, from side view. \textbf{f} The sliding barrier of the five materials. The \textit{x} axis is sliding order parameter $u_s$. We use cosine function to fit the potential energy curve. $\Delta$ is the barrier height and $u_0$ is the sliding distance from AB to BA state. The upper panel represents the top views of the two minima and the intervening saddle point (SP). The elastic energy curve with \textbf{g} in-plane shear strain and \textbf{h} tensile strain. The y axes represent the energy difference per unit area. The potential energy curves are fitted by quadratic function to get elastic constant $C_{66}$ and $C_{11}$. All the data are calculated by MLIP with DFT accuracy. The energy density distribution of \textbf{i} shear and \textbf{j} tensile DWs in bilayer sliding ferroelectrics h-BN, g-GaN, 3R-MoS$_2$, 3R-WSe$_2$, and $\gamma$-InSe, calculated by soliton theory. The coefficients are fitted from \textbf{f-h}. The insets show the top view of atomic structures at DW.}
  \label{fig:1}
\end{figure}

In this paper, we use machine learning interatomic potentials (MLIPs) to study the DW of sliding ferroelectrics including h-BN, g-GaN, 3R-MoS$_2$, 3R-WSe$_2$, and $\gamma$-InSe. First, we derived the static properties of shear and tensile DWs through elastic energy and sliding potential barrier. Second, micrometer scale molecular dynamics simulations are performed over a range of electric fields and temperatures. In all materials, the limiting velocity of shear and tensile DWs closely matches the corresponding transverse and longitudinal acoustic phonon group velocity at $\Gamma$ point. As the DWs approach their respective limits, their characteristic widths exhibit Lorentz-like contraction in agreement with the analytical soliton theory. In h-BN and g-GaN, the velocities across fields and temperatures follow the relativistic-corrected superlubric equation. At a fixed field, the velocities increase upon cooling. while the DW velocities in other three materials show almost no temperature dependence over the whole electric field range. Thus, a universal acoustic limit governs the propagation even when the thermal response differs markedly among materials. Our work establishes sliding ferroelectrics as a versatile platform for exploring the relativistic dynamics of electrically driven solitons and the interplay between acoustic propagation and energy dissipation.

\section{Results}
\label{sec:results}

\subsection{Static properties of domain wall}
\label{sec:static}

To study the DW motion in sliding ferroelectrics, we choose five typical two-dimensional vdW materials [see Fig.~\ref{fig:1}(a)--(e)]. In all five bilayers, an in-plane translation of one layer relative to the other connects the oppositely polarized AB and BA stackings. The layers differ in thickness, from a single atomic plane in h-BN and g-GaN to three in 3R-MoS$_2$ and 3R-WSe$_2$ and four in $\gamma$-InSe. With the exception of g-GaN, all four other materials have been experimentally prepared, and the ferroelectricity is detected \cite{yasuda2021science,stern2021science,wang2022naturenano,sui2023naturecom,jin2026naturecom}. To extend our investigation of sliding ferroelectrics with single atomic plane per layer beyond h-BN, we include g-GaN, which has been theoretically predicted to exhibit sliding ferroelectricity \cite{xu2024jpcm,wang2023prb}.

In sliding ferroelectrics, polarization switching proceeds exclusively through the propagation of pre-existing DW. Across a DW, the relative displacement $u_s$ of bilayer changes from zero in AB to $u_0$ in BA. Spreading the displacement over a wider region lowers the elastic energy at the cost of a larger area of unfavorable stacking. We determine the two energy scales independently from the sliding barrier $\Delta$ [Fig.~\ref{fig:1}(f)] and the in-plane elastic constants [Fig.~\ref{fig:1}(g) and (h)]. Fig.~\ref{fig:1}(f) shows the potential energy landscapes along the minimum-energy sliding path connecting the two energetically degenerate AB and BA stackings. All materials exhibit a single barrier at the intermediate saddle point (SP), and their energy profiles are well described by a cosine potential. The sliding barrier varies considerably among materials, ranging from 1.29~meV/atom in h-BN to 7.21~meV/atom in g-GaN, with intermediate values of 2.74--3.18~meV/atom in 3R-MoS$_2$, 3R-WSe$_2$, and $\gamma$-InSe. The sliding distance $u_0$ between the two minima increases from 1.45~\AA{} in h-BN to 2.34 \AA{} in $\gamma$-InSe. 

The elastic energy densities exhibit quadratic dependence on both in-plane shear and tensile strains [Fig.~\ref{fig:1}(g) and (h)], from which we extract the elastic constants $C_{66}$ and $C_{11}$, respectively. Among the five materials, h-BN exhibits the highest in-plane stiffness $C_{66}$ = 209.9~N/m and $C_{11}$ = 573.4~N/m, whereas $\gamma$-InSe exhibits the lowest $C_{66}$ = 27.2~N/m and $C_{11}$ = 87.3~N/m. In all five materials, $C_{11}$ substantially exceeds $C_{66}$, indicating a higher elastic energy cost for tensile deformation than for shear deformation.

The competition between in-plane elasticity and interlayer stacking energy determines the equilibrium width and energy of the DWs. For a static straight DW centered at $x_0$, the soliton theory (Sec.~\ref{sec:theory}) gives the excess energy density $\mathcal{H}_0(x)$ and characteristic width $\xi_0$
\begin{equation}
\mathcal H_0(x)=2\Delta\,\sech^2\!\left(\frac{x-x_0}{\xi_0}\right),
\quad \xi_0=\frac{u_0}{\pi}\sqrt{\frac{\lambda}{2\Delta}}.
\label{eq:width}
\end{equation}

The effective stiffness $\lambda$ is set by the shear modulus $C_{66}/4$ for sliding parallel to the DW and by the longitudinal modulus $C_{11}/4$ for sliding normal to it. These geometries define shear and tensile DWs, respectively.

\begin{figure*}[!htbp]
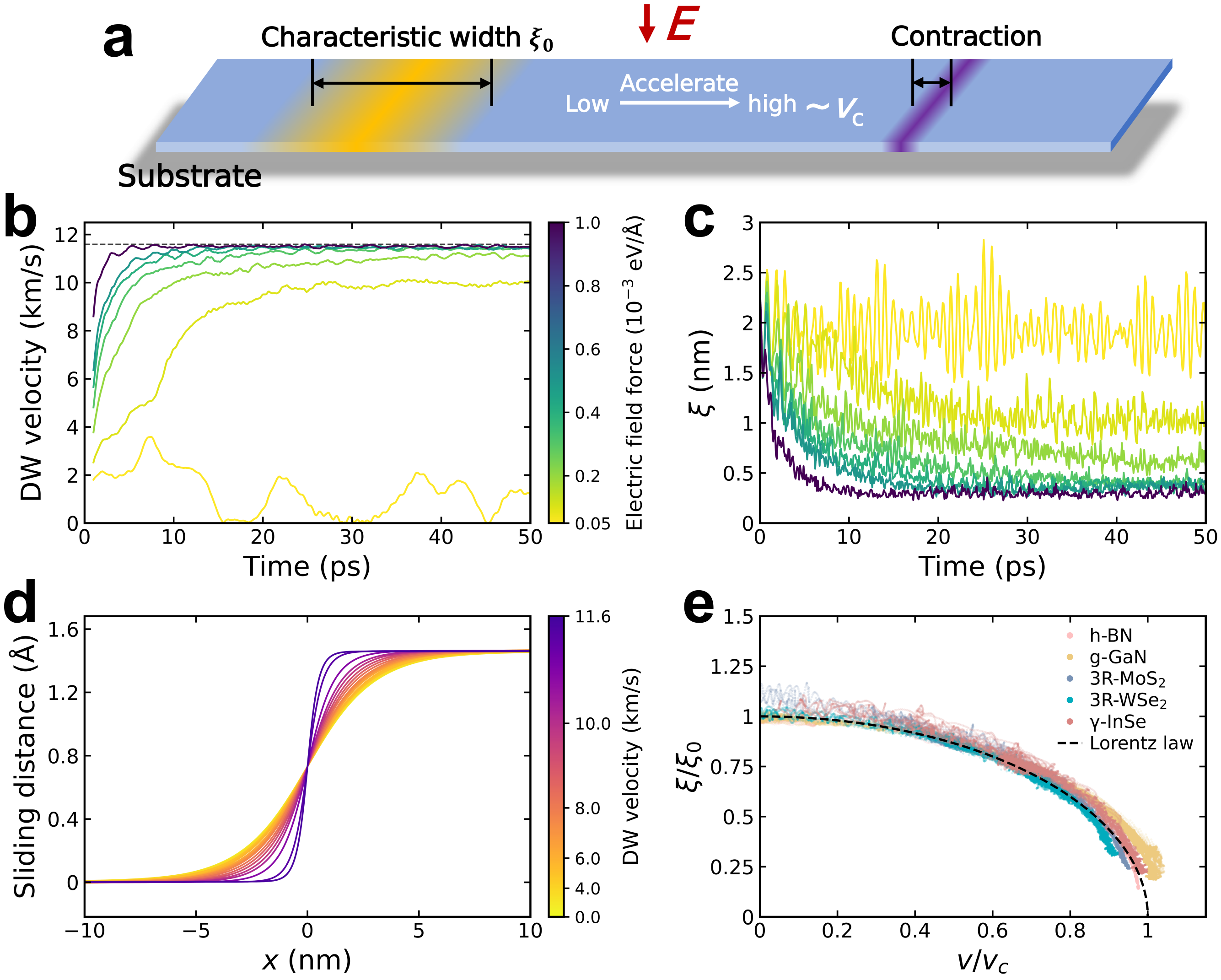

  \centering
  \DWfigure{\linewidth}{fig2.png}
  \caption{\textbf{Lorentz-like contraction of DW.} \textbf{a} Schematic diagram of Lorentz-like contraction of DW driven by electric fields at high velocity. Curve of shear DW \textbf{b} velocity and \textbf{c} characteristic width $\xi$ over time in h-BN at 100~K, the color bar marks different electric field force 0.05, 0.1, 0.2, 0.3, 0.4, 0.5, 1 meV/\AA{}. \textbf{d} The shear DW shape in h-BN, denoted by sliding order parameter $u_s$, fitted by soliton form, the color bar marks the different velocity. \textbf{e} The relationship of DW characteristic widths and DW velocities in five materials, plotted by dots with different color. Characteristic widths are normalized to their static value $\xi_0$, and velocities are normalized to their limiting velocities $v_c$. The dash line represents the inverse Lorentz factor.}
  \label{fig:2}
\end{figure*}

Changing the wall orientation leaves the peak energy density $2\Delta$ unchanged but alters the characteristic width [see Fig.~\ref{fig:1}(i) and (j)]. Since $C_{11}>C_{66}$ in all five bilayers, tensile DWs are wider than shear DWs by a factor of $\sqrt{C_{11}/C_{66}}$, ranging from 1.58 to 2.28. The predicted shear DWs width ranges from 0.60~nm in g-GaN to 1.92~nm in h-BN, compared with 0.66 and 1.97~nm, respectively, from fits to the relaxed atomic structures. It is worth note that we adopt the characteristic width $\xi_0$, which emerges naturally as the intrinsic length scale of the sine-Gordon (SG) solution. However, the spatial extent of interlayer sliding considerably exceeds $\xi_0$. The SG soliton approaches its asymptotic states exponentially and extends to infinity on both sides. Consequently, DW has no sharp geometric boundaries, giving rise to different definitions of its width. For example, although the shear DW in h-BN has a characteristic width of only 1.92~nm, displacement evolves from $0.05u_0$ to $0.95u_0$ over a distance of $5.08\xi_0\approx9.8 nm$, consistent with the broad energy density profile in Fig.~\ref{fig:1}(i).

\subsection{Lorentz-like contraction of domain wall}
\label{sec:contraction}
The equilibrium DW profiles established above provide a natural reference for examining the structural evolution of traveling DWs. In particular, it remains unclear whether a DW retains its equilibrium shape as it accelerates toward its limiting velocity. To address this question, we track both the position and the characteristic width of the shear DW in h-BN under seven different out-of-plane electric field strengths. Fig.~\ref{fig:2}(b) shows the time evolution of the DW velocity, determined from the time derivative of the wall center $x_0(t)$ using a sliding window of 2 ps. Following an initial acceleration stage, the DW approaches a field-dependent terminal velocity. Stronger electric fields lead to faster acceleration and higher terminal velocities. At sufficiently high fields, the terminal velocity becomes increasingly insensitive to the driving field, approaching a limiting value of approximately 11.6 km/s. 

\begin{figure*}[tbp]
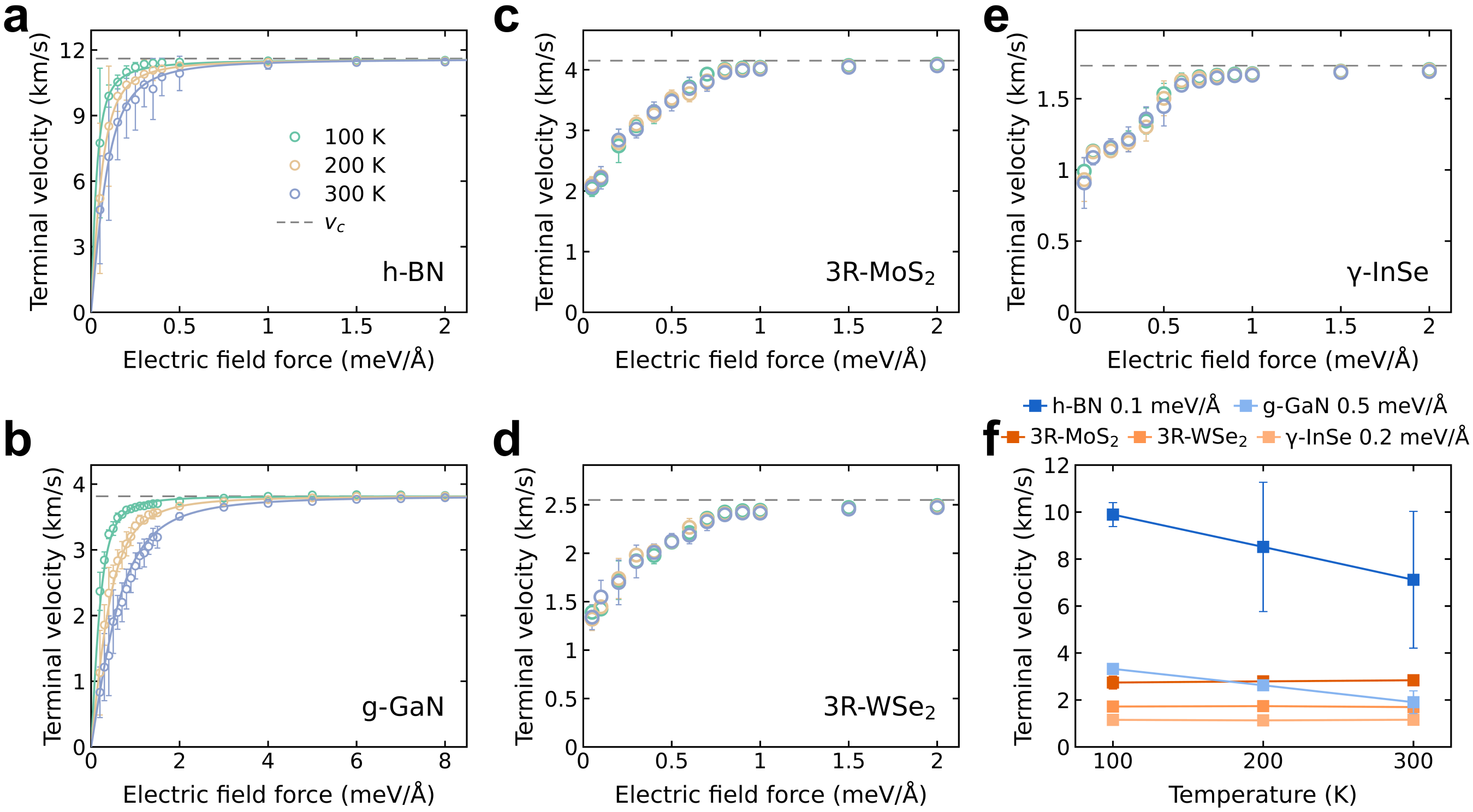

  \centering
  \DWfigure{\linewidth}{fig3.png}
  \caption{\textbf{DW dynamics of field and temperature dependence.} The terminal velocity of shear DW under different temperatures and electric fields. Each error bar is derived from 12 data points of twin DWs in 6 repeated calculations. h-BN and g-GaN are fitted by relativistic-corrected superlubric motion model. \textbf{f} directly shows the cooling-promoted acceleration of h-BN and g-GaN, contrast with the temperature-insensitive behavior of the others.}
  \label{fig:3}
\end{figure*}

Concomitant with the acceleration procedure, we notice that the DW width undergoes a pronounced contraction [see Fig.~\ref{fig:2}(c)]. We extract the instantaneous characteristic width $\xi(t)$ by fitting the sliding order parameter $u_s(x)$ of DW configuration to the soliton solution of SG equation in each snapshot. The DW narrows rapidly during acceleration and subsequently fluctuates around a steady width as the velocity saturates. This contraction becomes particularly pronounced at high fields. The correlated evolution of the DW velocity and width suggests that the contraction is intrinsically associated with the DW velocity.

To intuitively reveal this relationship, we plot velocity-dependent DW configuration diagram, by grouping all the instantaneous DW configurations into 24 velocity bins of 0.5 km/s each. Within each bin, we average the DW configurations and fit the results to the soliton solution [Fig.~\ref{fig:2}(d)]. As the mean DW velocity increases from 0.211 to 11.526 km/s, the characteristic width decreases from 1.924 to 0.311 nm, corresponding to a contraction of 83.8\%. Remarkably, the total sliding distance $u_0$ remains nearly unchanged, varying only between 1.453 and 1.477 \AA{}. Thus, increasing the DW velocity primarily compresses the spatial transition between the two stable stacking configurations while preserving their relative sliding displacement.

The observed narrowing of the DW can be naturally understood in terms of Lorentz contraction. Owing to the Lorentz invariance of the SG equation, its traveling soliton solution acquires a contracted width determined by the inverse Lorentz factor (see Sec.~\ref{sec:theory} for the derivation),
\begin{equation}
\frac{\xi(v)}{\xi_0}=\sqrt{1-\frac{v^2}{v_c^2}},
\qquad v_c=\sqrt{\frac{\lambda}{\rho}},
\label{eq:lorentz}
\end{equation}
where $v_c$ is the limiting velocity of DW, analogous to the speed of light in special relativity and $\rho$ is the mass density. To quantitatively examine this prediction, we extend our analysis to all five sliding ferroelectrics. Fig.~\ref{fig:2}(e) shows the dynamical DW width normalized to its static value, $\xi(v)/\xi_0$, as a function of the normalized velocity $v/v_c$. Both the DW width and velocity are evaluated over a common 6~ps sliding window to suppress thermal fluctuations. The black dashed curve represents the inverse Lorentz factor, with $v_c$ independently determined from the elastic properties of each material. Despite the nearly sevenfold variation in $v_c$, the normalized data for all five materials collapse onto a common curve that closely follows the analytical prediction. This quantitative agreement demonstrates that the Lorentz contraction predicted by the soliton theory is realized across sliding ferroelectrics with markedly different structures and elastic properties.

\subsection{Temperature and field dependent domain wall dynamics}
\label{sec:terminal}

Within the ideal undamped SG model, even an arbitrarily weak constant driving force can continuously accelerate a DW to the $v_c$. However, in real materials, DW motion is inevitably accompanied by damping and energy dissipation. A steady state can be reached when the power of the driving field balances the energy dissipation, leading to a terminal velocity which depends on both the electric field and temperature and can be substantially lower than $v_c$.

Therefore, we plot the terminal velocities of shear DWs in the five sliding ferroelectrics at 100, 200, and 300~K (see Fig.~\ref{fig:3}). In all five materials, the DW velocity increases with increasing electric field and gradually approaches a material-specific limiting velocity with two distinct types of temperature dependence emerge. In h-BN and g-GaN [Figs.~\ref{fig:3}(a) and (b)], the DW velocity increases markedly upon cooling, particularly in the low-field regime. For example, at electric field force of 0.2~meV/\AA{}, decreasing the temperature from 300 to 100~K increases the DW velocity from 9.40 to 10.99~km/s in h-BN and from 0.83 to 2.37~km/s in g-GaN. This cooling-enhanced DW motion is characteristic of superlubric dynamics, in which the suppression of thermal corrugation at lower temperatures reduces kinetic friction. With increasing field, the temperature dependence progressively weakens, and the velocity curves at different temperatures converge toward to the limiting velocities.

The previously proposed superlubric motion model accounting for field-induced and thermal corrugation, describes the DW velocity in h-BN effectively. Although the model captures the anomalous temperature dependence, it predicts an infinite increase in velocity with increasing field. A high-velocity correction is therefore required to account for the observed relativistic limit. Following the traveling soliton solution of SG equation, we incorporate Lorentz transformation into the superlubric motion model. This yields the relativistic-corrected superlubric motion equation (see Sec.~\ref{sec:theory}),
\begin{equation}
v(E,T)\propto\frac{E}{\sqrt{c_E E^\theta+c_T(k_{\mathrm B}T)^2+E^2/v_c^2}}.
\label{eq:law}
\end{equation}

In the low-velocity regime, Eq.~\eqref{eq:law} recovers the original superlubric motion model. At sufficiently high fields, the relativistic correction dominates, and the DW velocity asymptotically approaches $v_c$, irrespective of temperature. As shown by the solid curves in Figs.~\ref{fig:3}(a) and (b), Eq.~\eqref{eq:law} quantitatively reproduces the MD results over the entire range of driving fields and temperatures, yielding limiting velocities of 11.61 and 3.82~km/s for h-BN and g-GaN, respectively.

In contrast, 3R-MoS$_2$, 3R-WSe$_2$, and $\gamma$-InSe exhibit remarkably weak temperature dependence [Figs.~\ref{fig:3}(c)--(e)]. The velocity curves at the three temperatures nearly overlap throughout the investigated field range, with high-field velocities approaching approximately 4.1, 2.5, and 1.7~km/s, respectively. Importantly, this temperature insensitivity persists even at velocities well below the saturation regime, suggesting that the energy dissipation mechanism in these materials with muti atomic planes per layer differ from that in h-BN and g-GaN with single atomic plane per layer. It also indicates that the cooling-promoted superlubric behavior is characteristic of sliding ferroelectrics with single atomic plane per layer.

\begin{figure}[!htbp]
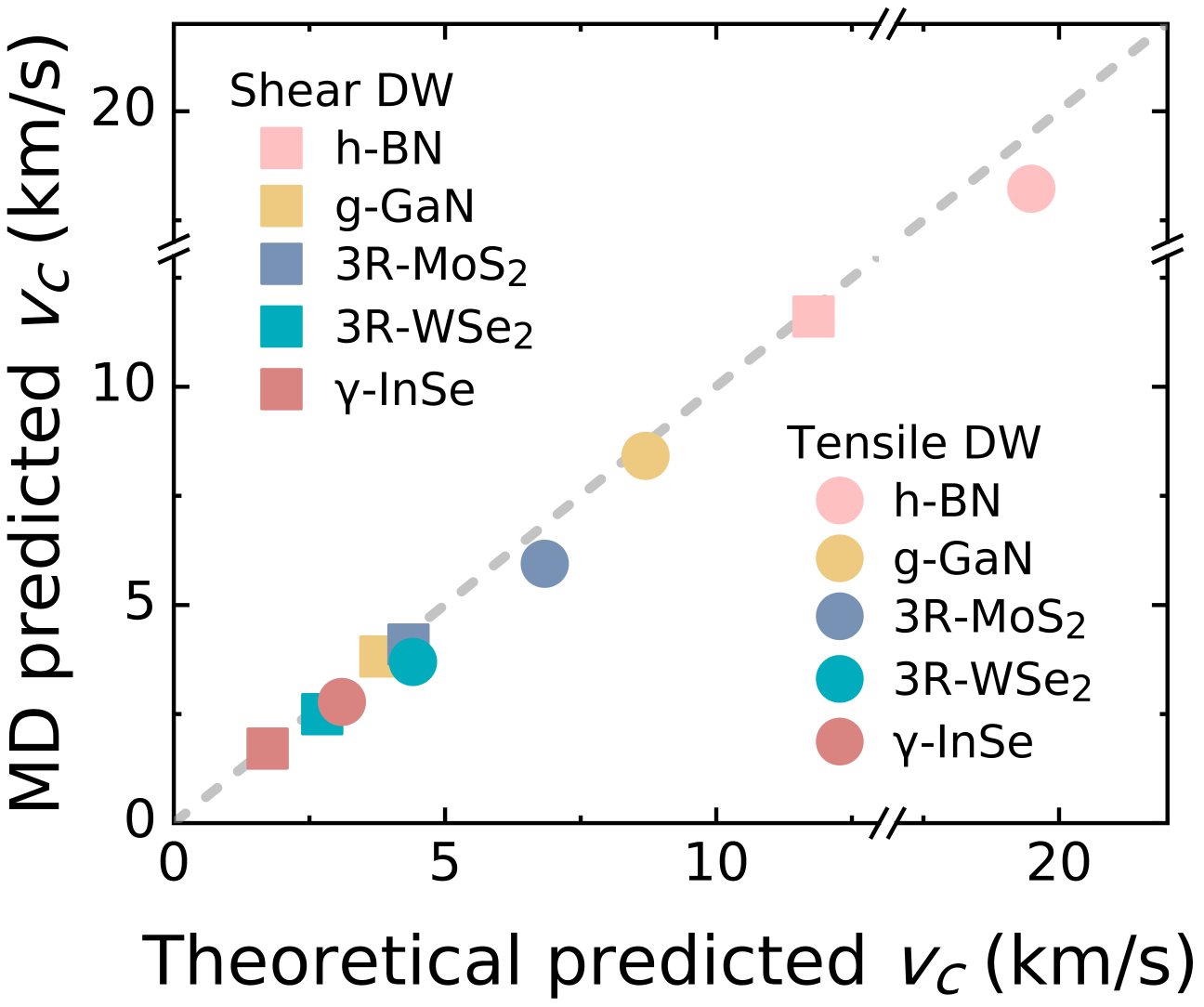

  \centering
  \DWfigure{\linewidth}{fig4.png}
  \caption{\textbf{The prediction of limiting velocities.} The comparison of limiting velocities fitted by MD simulations of DWs under electric field and these inferred by soliton theory. Limiting velocities of two DW types in five materials are marked in the figure.}
  \label{fig:4}
\end{figure}

We further extend the analysis to the tensile DW. The limiting velocities extracted from MD simulations with those predicted by the soliton theory for both two types in all five materials are shown in Fig.~\ref{fig:4}. The limiting velocities arrange about 2-20~km/s, with tensile DWs consistently exhibiting higher values than their shear counterparts because of the larger longitudinal elastic stiffness. For shear DWs in h-BN and g-GaN, the theoretically predicted $v_c$ of 11.79 and 3.81~km/s agree with the fitted values to within 2\%. The overall agreement across different materials and DW types indicates that the $v_c$ is an intrinsic property determined by the elastic and inertial characteristics of the material. While the dissipative dynamics determine how rapidly a DW approaches its limiting velocity, the limiting velocity itself is governed by the soliton dynamics.

\begin{figure*}[tbp]
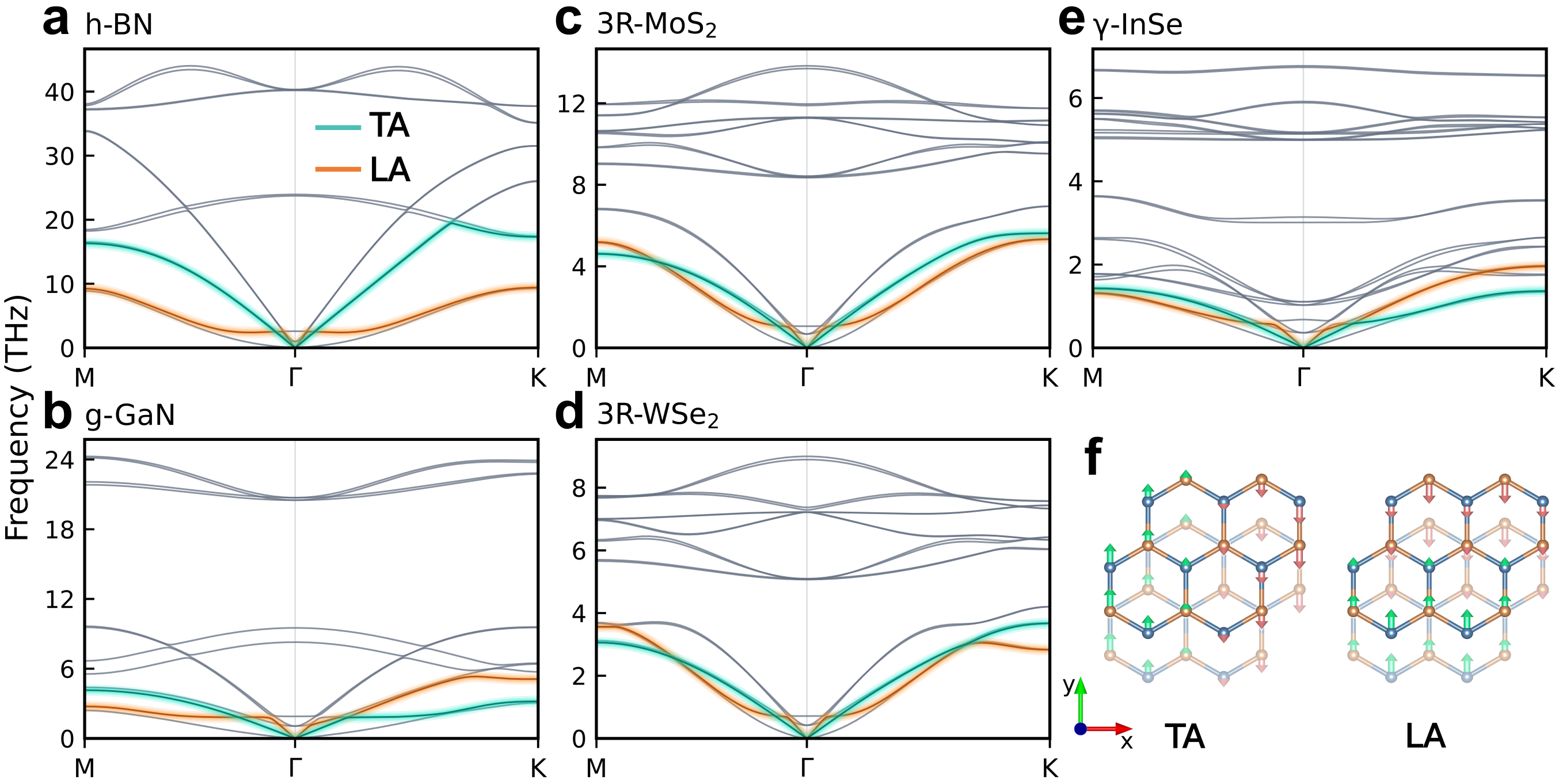

  \centering
  \DWfigure{\linewidth}{fig5.png}
  \caption{\textbf{The phonon spectrum of five materials.} The green and orange line marks the transverse acoustic and longitudinal acoustic vibration mode. \textbf{f} Visualization of the vibration modes from top view.}
  \label{fig:5}
\end{figure*}

\section{Discussions}
\label{sec:discussion}

Experimental evidence for Lorentz contraction in magnetic DWs has previously been obtained by inferring the DW width from the saturation velocity within a one-dimensional model of DW motion. In the present work, the atomistic resolution of molecular dynamics simulations allows us to directly resolve the instantaneous sliding profiles of moving ferroelectric DWs. The characteristic width is extracted from the spatial distribution of the sliding order parameter without imposing any velocity-dependent constraint. This enables an independent structural test of the Lorentz contraction predicted by soliton theory across five sliding ferroelectrics.

The static width and limiting velocity of a DW are intimately connected. Combining the static and traveling soliton solutions of the SG equation yields
\begin{equation}
v_c=\frac{\pi}{u_0}\sqrt{\frac{2\Delta}{\rho}}\xi_0.
\end{equation}
Within a given material, shear and tensile DWs share the same stacking potential and effective mass density. Consequently, the ratio of their limiting velocities is identical to that of their static widths, both determined by the elastic anisotropy $\sqrt{C_{11}/C_{66}}$. The microscopic origin of this acoustic velocity limit lies in the redistribution of lattice strain accompanying DW motion. The spatial variation of interlayer displacement across a DW generates localized in-plane strain fields in both layers. As the DW advances, these strain fields must be continuously established ahead of the wall and relaxed behind it. The rate at which the lattice responds to such deformations is governed by the propagation of elastic waves. For shear and tensile DWs, the atomic displacements are perpendicular and parallel to the propagation direction, respectively, corresponding to the polarizations of the in-plane TA and LA phonon [Fig.~\ref{fig:5}(f)]. The long-wavelength group velocities of these acoustic branches thus set the respective velocity limits for coherent DW propagation.

The approach to this acoustic limit is accompanied by Lorentz contraction. As the DW accelerates, the same interlayer sliding displacement is accommodated within an increasingly narrow region, resulting in steeper displacement gradients and higher local elastic energy. Within the SG model, the DW energy per unit length increases as $\mathcal{E}(v)=\mathcal{E}_0\xi_0/\xi(v)$ and diverges as $v$ approaches $v_c$. Consequently, further acceleration requires an increasingly large energy input, leading to velocity saturation. The contraction also broadens the wave-vector spectrum of the DW, potentially enhancing its coupling to short-wavelength lattice vibrations. When a phonon mode satisfies the phase-matching condition $\omega_{\nu}(\mathbf{q})=\mathbf{q}\cdot\mathbf{v}$, the moving DW can emit Cherenkov-like phonon radiation \cite{carusotto2012arxiv,salje2017afm,zubova2005physicad,riva2025prb}. Such radiation provides an additional dissipation channel that may further hinder DW acceleration near the acoustic limit.

The contraction also offers insight into the progressive disappearance of the temperature dependence at high velocities. Let $v_0(E,T)$ denote the velocity predicted by the original superlubric motion model \cite{ke2025prl}. The relativistically corrected velocity satisfies
\begin{equation}
\left(\frac{\partial\ln v}{\partial\ln T}\right)_E
=\left[\frac{\xi(v)}{\xi_0}\right]^2
\left(\frac{\partial\ln v_0}{\partial\ln T}\right)_E,
\end{equation}
assuming a temperature-independent $v_c$. Thus, the thermal sensitivity of the DW velocity is suppressed by the square of the normalized DW width. As the DW approaches its limiting velocity, even substantial changes in microscopic friction produce only small variations in velocity. This relation accounts for the convergence of the velocity curves at different temperatures in h-BN and g-GaN [Figs.~\ref{fig:3}(a) and (b)].

In 3R-MoS$_2$, 3R-WSe$_2$, and $\gamma$-InSe, however, the weak temperature dependence persists well below the acoustic limit, where Lorentz contraction remains modest. A particularly revealing comparison is between g-GaN and 3R-MoS$_2$, which exhibit similar limiting velocities but markedly different thermal responses. At a driving force of 0.2~meV/\AA{}, cooling from 300 to 100~K increases the DW velocity in g-GaN by nearly a factor of three, whereas the corresponding variation in 3R-MoS$_2$ is less than 4\%. This contrast may originate from the different atomic structures of the constituent layers. The single-atomic-plane layers of h-BN and g-GaN are susceptible to thermally induced corrugations, which contribute to kinetic friction. In comparison, the finite thickness of the constituent layers in 3R-MoS$_2$, 3R-WSe$_2$, and $\gamma$-InSe may enhance their bending rigidity and suppress thermal corrugations \cite{jiang2023apl}. Moreover, the additional internal vibrational degrees of freedom provide alternative channels for energy transfer from the moving DW to the lattice. These mechanisms may reduce the relative contribution of thermal corrugations to the overall dissipation, resulting in weakly temperature-dependent DW motion.

Another important question is whether the near-sonic regime can be accessed experimentally without inducing dielectric breakdown.
Taking h-BN as an example, at 100 K, a driving force of only 0.2 meV/\AA{} per atom accelerates the shear DW to approximately 95\% of its limiting velocity [Fig.~\ref{fig:3}(a)]. Using the stacking-dependent Born effective charges \cite{ke2025prl}, we estimate that an out-of-plane electric field of approximately 0.32 V/nm would generate the same local driving force at the point of maximum electromechanical coupling within the DW. This field scale is substantially below the experimentally reported out-of-plane dielectric breakdown fields of h-BN, ranging from 1.2 to 2.1 V/nm \cite{hattori2015acsnano,ranjan2021acsaelm}. These estimates motivate experimental investigations of near-sonic DW propagation and the associated Lorentz contraction in sliding ferroelectrics.

\section{Computational Methods and Theory}
\label{sec:methods}

\subsection{Machine learning interatomic potentials}
\label{sec:mlip}

The potential energy surfaces of different materials are described by Deep Potential (DP) models we developed and deployed in previous works, for h-BN \cite{he2024acta,he2025prl,wang2026prl}, 3R-MoS$_2$ \cite{bian2024science,shi2025prb}, 3R-WSe$_2$, and $\gamma$-InSe \cite{dai2026npjcom}, respectively. According to the previous study, all the DP models can accurately predict the energy and atomic force of the structure with density functional theory (DFT) level accuracy, and also can efficiently describe the critical physical property of the materials. For g-GaN, we use the pretrained large atomic model DPA4C-NEO-OMAT24 by finetuning it with 100 DFT results, covering all stacking configurations \cite{li2026arxiv}. The 100 structures are primitive cell containing 4 atoms. DFT calculations are performed by Vienna ab initio simulation package (VASP) \cite{kohn1965pr,hohenberg1964pr,kresse1996cms,kresse1996prb}. Plane-wave basis set with a cutoff energy of 500 eV \cite{kresse1999prb}, and the exchange-correlation energy of electrons is described in the generalized gradient approximation using the PBE Functional \cite{perdew1996prl}. The Brillouin zone is sampled with $15\times15\times1$ Monkhorst-Pack k-mesh \cite{monkhorst1976prb}. The van der Waals correction is employed by optB86b-vdW functional \cite{dion2004prl,klime2011prb}. The finetuning procedure is set to 1000 steps and then compressed for greatly improve inference efficiency. The final model for g-GaN is with the accuracy of 0.4 meV/atom for energy and 7 meV/\AA{} for atomic force.

\subsection{Molecular dynamic simulations}
\label{sec:md}

The structures for molecular dynamics (MD) simulation of h-BN, g-GaN, 3R-MoS$_2$, 3R-WSe$_2$, and $\gamma$-InSe contains 160,000, 160,000, 48,000, 48,000, 32,000 atoms, with the length along \textit{x} axis about 2.5, 3, 0.6, 0.6, 0.4~$\mu$m, respectively. All the structures contain two twin 180$^\circ$ DWs. We choose two types of DW, shear and tensile DWs whose angle between the burgers vector and the DW direction is 0$^\circ$ and 90$^\circ$ \cite{he2024acta}. The shear DW possesses out-of-plane flatness and the tensile DW possesses out-of-plane bending after free-standing relaxation. Shear DW is the most energy favorable among the four types, it is thus also the easiest to exist in experiments. The MD simulations are performed by Large-scale Atomic/Molecular Massively Parallel Simulator (LAMMPS) and DeePMD-kit \cite{thompson2022cpc,zhang2018prl,zeng2025jctc}. The simulations are performed with periodic boundary condition along \textit{x} and \textit{y} axis, and $>20$ \AA{} vacuum along z axis. The simulations adopt the isobaric-isothermal (NPT) ensemble with temperature at 100, 200, 300~K and pressure set at 1 bar, only allow the \textit{x} and \textit{y} axis varying. The time step is set to 1 fs, equilibrium run for 100 ps, and output a trajectory per 0.1 ps. Different random seeds for initializing atom velocities can yield different DW velocities, therefore, we repeat the calculation with 6 different random seeds to verify the reliability of results.  

To avoid the out-of-plane bending of the free-standing film structure, we introduce Lennard-Jones (LJ) potential to model the substrate beneath bilayers as a rigid, laterally uniform plane parallel to the films \cite{aitken2010jap,evans2017jcp}. The substrate interacted directly with atoms in the lower layer through the LJ93 potential,
\[
  V(d)=\epsilon\left[\frac{2}{15}\left(\frac{\sigma}{d}\right)^9-\left(\frac{\sigma}{d}\right)^3\right],
\]
where $d$ is the distance from an atom to the substrate plane. The interaction is truncated at 12~\AA{}. We used $\epsilon$ = 0.05~eV for all materials and chose $\sigma$ = 3.8445~\AA{} to place the potential minimum at 3.30~\AA{}. The plane is fixed at 3.30~\AA{} below the lowest atom in the initial lower layer. For the structures with tensile DW, two substrates are symmetrically added to the upper and lower layers to suppress the intrinsic out-of-plane bending at DW position, which facilitates to the acceleration of DW to its limiting velocities.

Applying an electric field to the system is achieved by setting external forces to atoms as an equivalent method. To simulate out-of-plane electric field, the opposite forces acting on upper and down layers are along \textit{y} axis for shear DW and \textit{x} axis for tensile DW. The absolute value is set from 0.05 to 8~meV/\AA{}. This uniform force application approach can achieve the same physical results as adding force by using the inferred Born effective charge of each step, but may overestimate the absolute DW velocity under the same electric field \cite{shi2025prb,ke2025prl}. It is a common approximation method used in molecular dynamics simulations of dielectric materials, which could capture the key physical feature of electrical field influence. The recent theoretical and experimental works in sliding ferroelectrics also highlight its ultrafast switching dynamics and inertial motion \cite{he2024acta,bian2024science}, demonstrating that reliable results can be obtained by this approximation method.

Harmonic phonon dispersions are calculated using the finite-displacement method. The relaxed AB-stacked bilayers are expressed in primitive hexagonal cells and expanded into \(10\times10\times1\) supercells. Forces for symmetry-inequivalent displacements of \(\pm0.01\) Å are evaluated with MLIPs in LAMMPS. Second-order force constants are obtained by central differences and constrained by the acoustic summation. Phonopy diagonalized the mass-weighted dynamical matrices along \(M\!-\!\Gamma\!-\!K\) \cite{togo2023jpcm}. The LA and TA branches are identified near \(\Gamma\) by their longitudinal and in-plane transverse polarizations, respectively, and tracked along the path using eigenvector overlaps between adjacent wave vectors.

\subsection{Soliton theory of domain wall}
\label{sec:theory}

The formation of DW in sliding ferroelectrics is governed by the competition between interlayer stacking energy and elastic energy associated with in-plane lattice distortion. These two energy terms can be written as functions of the sliding distance $u_s$. we can treat the interlayer sliding distance as a (1+1) dimensional classical scalar field $u_s(x,t)$, and discuss it by field theory to further understand the properties of the DW from the fundamental physical perspective \cite{shi2025prb}. It is necessary to start with the Lagrangian density:
\begin{equation}
\begin{aligned}
\mathcal L &= \frac{\rho}{2}(\partial_t u_s)^2
 -\frac{\lambda}{2}(\partial_x u_s)^2 - V(u_s),\\
V(u_s)&=\frac{\Delta}{2}\left[1-\cos\!\left(\frac{2\pi u_s}{u_0}\right)\right],
\end{aligned}
\label{eq:lag}
\end{equation}
where $\rho$ is the mass density, and $\lambda$ is the coefficient of energy cost with in-plane lattice distortion. For two equivalent, freely deformable layers with a stationary center of mass, $u_1=-u_2=u_s/2$. With $\rho_{\mathrm{1L}}$ the monolayer mass per area, the kinetic energy density is,
\begin{equation}
\begin{aligned}
\frac{\rho}{2}(\partial_t u_s)^2
 &=\frac{\rho_{\mathrm{1L}}}{2}
 \left[(\partial_t u_1)^2+(\partial_t u_2)^2\right]\\
 &=\frac{\rho_{\mathrm{1L}}}{4}(\partial_t u_s)^2.
\end{aligned}
\label{eq:kinetic}
\end{equation}

The same reduction applies to the elastic energy,
\begin{equation}
\begin{aligned}
\frac{\lambda}{2}(\partial_x u_s)^2
 &=\frac{C_{\alpha\alpha}^{\mathrm{1L}}}{2}
 \left[(\partial_x u_1)^2+(\partial_x u_2)^2\right]\\
 &=\frac{C_{\alpha\alpha}^{\mathrm{1L}}}{4}(\partial_x u_s)^2.
\end{aligned}
\label{eq:elastic}
\end{equation}

Hence,
\begin{equation}
\rho=\frac{\rho_{\mathrm{1L}}}{2}=\frac{\rho_{\mathrm{2L}}}{4},
\qquad \lambda=\frac{C_{\alpha\alpha}^{\mathrm{1L}}}{2}=\frac{C_{\alpha\alpha}^{\mathrm{2L}}}{4}.
\label{eq:coeff}
\end{equation}

Where $C_{\alpha\alpha}^{\mathrm{2L}}$ is elastic coefficient, $C_{66}^{\mathrm{2L}}$ for shear DWs and $C_{11}^{\mathrm{2L}}$ for tensile DWs fitted in Fig.~\ref{fig:1}(g) and (h). $V$ is the energy barrier in Fig.~\ref{fig:1}(f). We set the energy of AB (BA) state as the potential energy zero point, and use the barrier height ($\Delta$) and the sliding distance from AB to BA state ($u_0$) to fit the curve. Substitution of Eq.~\eqref{eq:lag} and \eqref{eq:kinetic} into the Euler-Lagrange equation, we get:
\begin{equation}
\begin{aligned}
\rho\,\partial_t^2 u_s-\lambda\,\partial_x^2 u_s
 &=-\frac{\partial V}{\partial u_s}\\
 &=-\frac{\pi\Delta}{u_0}\sin\!\left(\frac{2\pi u_s}{u_0}\right).
\end{aligned}
\label{eq:sg}
\end{equation}

This is a standard sine-Gordon (SG) equation, which describes the motion for the field $u_s$. We first examine the static solution of the equation:
\begin{equation}
\begin{gathered}
\partial_x^2 u_s=\frac{\pi\Delta}{\lambda u_0}\sin\!\left(\frac{2\pi u_s}{u_0}\right),\\
u_s(-\infty)=0,\qquad u_s(+\infty)=u_0.
\end{gathered}
\label{eq:static}
\end{equation}

The equation possesses soliton solution:
\begin{equation}
\begin{gathered}
u_s(x)=\frac{2u_0}{\pi}\arctan\!\left[\exp\!\left(\pm\frac{x-x_0}{\xi_0}\right)\right],\\
\xi_0=\frac{u_0}{\pi}\sqrt{\frac{\lambda}{2\Delta}}.
\end{gathered}
\label{eq:kink}
\end{equation}

The negative sign corresponds to the antisoliton solution obtained with opposite boundary conditions. $x_0$ is location of the soliton center and $\xi_0$ the characteristic width. Here, soliton and antisoliton of field $u_s$ represent the twin DWs in sliding ferroelectrics.

We can further determine the energy distribution of the DW. The Hamiltonian density is written as:
\begin{equation}
\begin{aligned}
\mathcal H(x)&=\frac{\partial\mathcal L}{\partial(\partial_t u_s)}\,\partial_t u_s-\mathcal L\\
 &=\frac{\lambda}{2}(\partial_x u_s)^2+V(u_s)\\
 &=2\Delta\,\sech^2\!\left(\frac{x-x_0}{\xi_0}\right).
\end{aligned}
\label{eq:density}
\end{equation}

Integrating yields the energy of the soliton:
\begin{equation}
\mathcal E_0=\int_{-\infty}^{\infty}\mathcal H(x)\,\mathrm dx
=\frac{2u_0}{\pi}\sqrt{2\lambda\Delta}.
\label{eq:energy}
\end{equation}

We next investigate the dynamic properties of the soliton. The soliton solution of undamped SG equation [Eq.~\eqref{eq:sg}] takes the form:
\begin{equation}
u_s(x,t)=\frac{2u_0}{\pi}
 \arctan\!\left[\exp\!\left(\pm\gamma\frac{x-x_0-vt}{\xi_0}\right)\right],
\label{eq:travel}
\end{equation}
where $\gamma=1/\sqrt{1-\beta^2}$, $\beta=v/v_c$, and $v_c=\sqrt{\lambda/\rho}$. $v$ is velocity of soliton and $v_c$ is actually the group velocity of in-plane transverse/longitudinal acoustic phonon mode for shear/tensile DW in sliding ferroelectrics. It plays the role of the speed of light, representing the physical limitation of DW velocity. Thus, the characteristic width and energy can be written as:
\begin{equation}
\xi(v)=\frac{\xi_0}{\gamma},\qquad \mathcal E(v)=\gamma\mathcal E_0.
\label{eq:boost}
\end{equation}

The above discussion is based on the undamped SG equation. In the real physical condition, the DW motion is accompanied by and thermal fluctuation and damping. Therefore, it can reach a terminal velocity under different temperature and electric field. The previous study establishes the temperature and field dependence of the shear DW velocity in h-BN as \cite{ke2025prl}:
\begin{equation}
v\propto\frac{E}{\sqrt{c_E E^\theta+c_T(k_{\mathrm B}T)^2}},
\label{eq:super}
\end{equation}
where $E$ is electric field. $c_E$ and $c_T$ are material-specific parameters, accounting for the influence of the electric field on corrugation height and the thermal effect respectively. Here, if we consider the situation at high velocity and derive from the above that there is a relativistic-like effect near the limiting velocity, we can perform speed parameterization by mapping unbounded proper velocity $v_0$ to bounded velocity $v$:
\begin{equation}
v=\frac{v_0}{\sqrt{1+v_0^2/v_c^2}},
\label{eq:correct}
\end{equation}

Eq.~\eqref{eq:super} can be transformed into the following form:
\begin{equation}
v\propto\frac{E}{\sqrt{c_E E^\theta+c_T(k_{\mathrm B}T)^2+E^2/v_c^2}}.
\label{eq:terminal}
\end{equation}

This is relativistic-corrected superlubric motion equation.

\section*{Acknowledgments}

This work was supported by the National Nature Science Foundation of China (Grants No. T2622060 and No. 12574108, and No. 12674120), Zhejiang Provincial Natural Science Foundation of China [No. DG26A040001], and Talent Hub for “AI+New Materials” Basic Research.

\section*{Data Availability}

All data supporting the findings reported in this manuscript are available from the authors upon reasonable request.


\bibliography{references}
\end{document}